# Spectroscopic evidence for spin-triplet $p_z$-wave superconductivity in $K_2Cr_3As_3$

Zihao Huang[1,3#], Zhan Wang[1,2#], Xiutong Deng[1,2#], Pucen Xiong[1,2], Xiao Lin[1,2], Bent Weber[3], Kun Jiang[1,2], Youguo Shi[1,2*], Geng Li[1,2,4#,*], Jiangping Hu[1,2,5*], Hong-Jun Gao[1,2,4*]

[1] *Beijing National Center for Condensed Matter Physics and Institute of Physics, Chinese Academy of Sciences, Beijing 100190, PR China*

[2] *School of Physical Sciences, University of Chinese Academy of Sciences, Beijing 100190, PR China*

[3] *School of Physical and Mathematical Sciences, Nanyang Technological University, Singapore 637371, Singapore*

[4] *Hefei National Laboratory, Hefei 230088, China*

[5] *New Cornerstone Science Laboratory, Institute of Physics, Chinese Academy of Sciences, Beijing 100190, China*

[#]These authors contributed equally to this work

[*]Correspondence authors, Email address: hjgao@iphy.ac.cn, jphu@iphy.ac.cn, gengli.iop@iphy.ac.cn, ygshi@iphy.ac.cn

# Abstract

Intrinsic spin-triplet *p*-wave superconductivity provides a fundamental setting for topological superconductivity, yet compelling experimental realizations remain exceedingly rare. The quasi-one-dimensional superconductor $K_2Cr_3As_3$ has emerged as a prominent candidate, with converging experimental signatures of spin-triplet pairing, but its superconducting order-parameter symmetry has remained unresolved. Here we report microscopic spectroscopic evidence for spin-triplet $p_z$-wave superconductivity in $K_2Cr_3As_3$. Scanning tunnelling spectroscopy reveals a V-shaped nodal superconducting gap that persists beyond the Pauli paramagnetic limit, together with strongly anisotropic vortices elongated along the $Cr_3As_3$ chains. Most notably, point-contact Andreev spectroscopy reveals a pronounced zero-bias conductance peak within the superconducting gap. Combined with junction calculations, we demonstrate that this zero-energy peak originates from zero-energy Andreev bound states generated by the sign reversal of a $p_z$-wave order parameter. Together, these results establish nodal spin-triplet $p_z$-wave pairing in $K_2Cr_3As_3$, realizing a rare intrinsic *p*-wave superconducting state and a crystalline setting for coupled Kitaev-chain physics.

# Introduction

Superconductivity arises from the coherent pairing of electrons into Cooper pairs, whose orbital and spin structures determine the symmetry and topology of the superconducting state. Conventional superconductors are predominantly described by spin-singlet $s$-wave pairing, whereas unconventional superconductors can host richer pairing symmetries and qualitatively distinct quasiparticle excitations[1–3]. Among them, spin-triplet $p$-wave superconductivity is particularly intriguing[4,5], as its odd-parity pairing structure provides a natural setting for intrinsic topological superconductivity. $p$-wave pairing also underlies the canonical one-dimensional Kitaev-chain model[6], which hosts Majorana zero modes at its boundaries[5,7]. The non-Abelian properties of such Majorana modes make them promising building blocks for fault-tolerant topological quantum computation[8,9]. Despite this fundamental interest, identifying intrinsic $p$-wave pairing in bulk crystalline superconductors remains a major experimental challenge.

The difficulty of establishing intrinsic spin-triplet $p$-wave superconductivity is exemplified by several long-standing candidate materials. $Sr_2RuO_4$ was widely regarded for decades as a chiral $p$-wave superconductor[10], but recent experiments have challenged this picture and its superconducting order-parameter symmetry remains under active debate[11,12]. The heavy-fermion superconductor $UTe_2$ has likewise emerged as a leading spin-triplet candidate, although its pairing symmetry remains controversial, with substantial sample dependence further complicating its identification[13–15]. More recently, the quasi-one-dimensional chromium-based superconductors $A_2Cr_3As_3$ ($A$ = Na, K, Rb, Cs) have emerged as a promising family for spin-triplet $p$-wave superconductivity[16–19]. Experimentally, these materials exhibit possible nodal superconductivity[17,20–24], upper critical fields far exceeding the Pauli paramagnetic limit[16,25], and multiple signatures consistent with spin-triplet pairing, including strong ferromagnetic spin fluctuations[21,23,26], spontaneous internal magnetic fields[22], spin nematicity[27] and a phase-sensitive $\pi$-phase response[28]. Theoretical studies identify spin-triplet $p_z$-wave pairing as the leading instability over physically realistic parameter regimes[29–31] and predict a topological nodal superconducting state supporting surface Majorana flat bands[31,32]. Combined with the intrinsic array of quasi-one-dimensional $Cr_3As_3$ chains, such a $p_z$-wave state would provide a natural crystalline analogue of coupled Kitaev chains. Despite these converging experimental and theoretical indications, direct microscopic identification of the superconducting order-parameter symmetry in $A_2Cr_3As_3$ has remained elusive.

Here, using scanning tunnelling microscopy and spectroscopy (STM/STS) down to 50 mK together with point-contact Andreev spectroscopy, we identify spin-triplet $p_z$-wave superconductivity in $K_2Cr_3As_3$. We observe a pronounced V-shaped superconducting gap characteristic of nodal pairing, with superconductivity persisting up to 14 T, well beyond the Pauli paramagnetic limit. Vortex imaging further reveals strongly anisotropic elliptical vortices elongated along the $Cr_3As_3$ chains, together with finite-energy vortex bound states. Most importantly, point-contact spectroscopy reveals a pronounced zero-bias conductance peak within the superconducting gap. Combined with junction calculations, we demonstrate that this zero-energy state originates from Andreev bound states generated by the sign reversal of a $p_z$-wave order parameter. Together, these results establish spin-triplet superconductivity with $p_z$-wave pairing symmetry in $K_2Cr_3As_3$, providing a rare crystalline realization of intrinsic $p$-wave superconductivity and a natural platform for coupled Kitaev-chain physics.

# Results

## Crystal structure of $K_2Cr_3As_3$ and the as-cleaved K -terminated surface

The $K_2Cr_3As_3$ single crystal exhibit a needle-like morphology and possess a quasi-one-dimensional structure composed of infinite $Cr_3As_3$ chains separated by K atoms (Fig. 1**a**). The compound crystallizes in a hexagonal lattice belonging to the $P\bar{6}m2$ (No. 187) space group[16]. For STM measurements, the $K_2Cr_3As_3$ crystals were cleaved to expose the $ac$ plane, where the $Cr_3As_3$ chains lie within the measurement plane. After cleaving in ultra-high vacuum, STM topographic images reveal a surface consisting of terraces separated by steps as well as extended flat regions (Fig. 1**b**). Atomic-resolution STM images obtained on the flat surface show parallel chains separated by $a_0 \approx 1$ nm, consistent with the reported lattice constant[16].

In addition, hole-like defects and irregular atomic structures are observed on the surface, which can be attributed to vacancies and the disordered arrangement of weakly bound K atoms (Fig. 1**c**). These observations suggest that the exposed surface is terminated by a K layer (Fig. 1**a**). We note that atomic resolution along the chain direction is difficult to resolve, a behavior that has also been reported in the quasi-one-dimensional material $Ta_2Pd_3Te_5$ when measured using a normal metallic tip[33]. This smoothing of the atomic corrugation may originate from the weak modulation of the local density of states along the closely packed K chains. Nevertheless, atomic-resolution imaging of the K atoms can be achieved on the $1\times2$-reconstructed K surface, giving $2c_0 \approx 0.85$ nm (Fig. 1**d**).

## Superconductivity beyond the Pauli limit

The superconducting transition temperature $T_c$ of the as-measured $K_2Cr_3As_3$ is approximately 6.2 K (Fig. 1**e**), consistent with the previously reported value[16]. To investigate its superconducting state, we measured the low-energy local density of states of $K_2Cr_3As_3$ down to a base temperature of 50 mK, well below $T_c$. A d*I*/d*V* line-cut taken along the arrow in Fig. 1**c** reveals the persistence of a V-shape superconducting gap (Fig. 2**a**) with residual in-gap density of states. The spatially averaged d*I*/d*V* spectrum (Fig. 2**b**) shows a superconducting gap of approximately 0.85 meV, corresponding to a BCS ratio $2\Delta/(k_B T_c) \approx 3.22$. Near the Fermi level, the spectrum exhibits a pronounced V-shaped superconducting gap, characteristic of a nodal superconducting order parameter.

To further elucidate the superconducting properties of $K_2Cr_3As_3$, we measured the evolution of the superconducting gap under an out-of-plane magnetic field $B_z$. As $B_z$ increases, the superconducting gap gradually becomes suppressed (Fig. 2**c**). Strikingly, the gap remains robust up to magnetic fields as high as 14 T, which significantly exceeds the Pauli paramagnetic limit of $H_P = \frac{\Delta}{\sqrt{2}\mu_B} \approx 10.4$ T. This pronounced violation of the Pauli limit establishes the unconventional nature of the superconducting state and strongly supports spin-triplet pairing.

## Anisotropic vortices and vortex bound states

We next investigate the vortices and vortex bound states in the superconducting state of $K_2Cr_3As_3$ under an applied magnetic field. The vortex structure was imaged using a normalized zero-bias conductance map, $\tilde{g}(r, 0\ mV) = \frac{dI}{dV}(r, 0\ mV)/\frac{dI}{dV}(r, 2\ mV)$, measured at $B_z = 12$ T. A vortex lattice is clearly observed (Fig. 3**a**). Individual vortices exhibit an anisotropic elliptical shape (Fig. 3**b**), elongated along the chain direction (the $\vec{c}$ axis).

From the vortex core center outward, the zero-bias conductance d*I*/d*V* (0 mV) decays with different rates along the $\vec{c}$ and $\vec{a}$ axes. By fitting the spatial decay with an exponential function (Fig. 3**c**), we extract anisotropic superconducting coherence lengths of $\xi_c \approx 15.4$ nm and $\xi_a \approx 6.3$ nm. These values are comparable to those reported for the spin-triplet superconductor candidate $UTe_2$[34,35]. Based on these coherence lengths, the orbital upper critical field is estimated to be $\mu_0 H_{c2} = \frac{\Phi_0}{2\pi\xi_a\xi_c} \approx 3.4$ T, which is much smaller than the applied magnetic field. Similar to cuprates, this pronounced discrepancy underscores the unconventional nature of the superconducting state[36].

The suppression of superconductivity around a vortex core can give rise to quasiparticle bound states[37,38], which may provide insights into the symmetry of the superconducting order parameter. We examine the vortex bound states through $dI/dV$ line-cuts (Fig. 3**d**) taken across the vortex core along both the $\vec{c}$ axis (cut#2) and the $\vec{a}$ (cut#1) axis. Consistent with the anisotropic vortex shape, the bound states extend over a longer distance along the $\vec{c}$ axis than along the $\vec{a}$ axis.

The vortex bound states appear as a pair of split peaks (~0.4 meV) inside the superconducting gap (Fig. 3**e**). These peaks are not located at zero bias, in contrast to the zero-bias peak expected for a topological vortex core associated with a chiral $p + ip$ order parameter or topological superconductivity. Instead, the observed spectra resemble the Caroli–de Gennes–Matricon bound states in the quantum limit[39].

## Zero-bias in-gap state in STM point-contact spectroscopy

Point-contact Andreev spectroscopy is a useful technique for probing the pairing symmetry of a superconducting order parameter, as different pairing symmetries can give rise to distinct Andreev bound states[40,41]. In our measurements, we gradually decreased the tip–sample distance to evolve the junction from the tunneling regime to the contact regime, thereby forming a normal metal–superconductor (N–S) junction, where N is the W tip and S is $K_2Cr_3As_3$ (Fig. 4**a**).

As the tip–sample distance decreases, the junction conductance $G_N$ increases, while the superconducting gap remains clearly visible and the overall spectral intensity increases (Fig. 4**b**). Strikingly, a zero-bias conductance peak emerges inside the superconducting gap with further increasing $G_N$. The emergence of this zero-bias peak can be clearly seen in the color maps of the $dI/dV$ spectra (Fig. 4**c**, top) and $d^3I/dV^3$ spectra (Fig. 4**c**, bottom) as a function of $G_N$. As $G_N$ increases further, the intensity of the zero-bias peak gradually reaches a saturated value and persists as a plateau (Fig. 4**d**). This behavior is illustrated by comparing spectra in the tunneling regime ($G_N = 0.13 \frac{2e^2}{h}$) with those in the contact regime ($G_N = 0.57 \frac{2e^2}{h}$ and $G_N = 0.73 \frac{2e^2}{h}$), where a saturated zero-bias peak is clearly observed (Fig. 4**e**).

To further establish the connection between the zero-bias conductance peak observed within the superconducting gap and the superconducting pairing symmetry, we theoretically model the point-contact spectra using a N–S junction (Fig. 4**a**). The crystallographic point group of $K_2Cr_3As_3$ crystal is $D_{3h}$, and the symmetry-allowed superconducting pairing states are summarized in **Table 1**. The strongly quasi-one-dimensional electronic structure, the observed V-shaped tunneling spectrum (Fig. 2), and previous microscopic calculations[29,30] favor a line-nodal $p_z$-wave state as a natural candidate. We therefore focus on the $p_z$-wave pairing state in the theoretical model. Within the Blonder–Tinkham–Klapwijk (BTK) framework[42], we calculate the differential conductance, $G(V, \theta)$, for the leading candidate pairing symmetries in two limiting geometries: quasiparticle injection normal to the nominal interface ($\theta = 0°$) and along the crystallographic chain direction ($\theta = 90°$).

Among the limiting junction geometries considered here, the $p_z$-wave state produces a pronounced zero-bias conductance peak for quasiparticle propagation along the chain direction (Supplementary Figure 4**a**, $\theta = 90°$), whereas propagation perpendicular to the chain direction yields a V-shaped gap spectrum (Supplementary Figure 4**a**, $\theta = 0°$). Because the crystallographic $z$ axis lies in the sample plane, while the sample is tilted by approximately (9.5°, -3°) relative to the scanner ($x$, $y$) axes and the microscopic tip geometry is unknown, the actual quasiparticle injection direction cannot be determined precisely. To account phenomenologically for this uncertainty, we model the measured spectrum as a weighted mixture of the two limiting injection geometries, $G(V) = xG(V, 90°) + (1 - x)G(V, 0°)$, with $x$ being an independent fitting parameter. The BTK fits not only reproduce the zero-bias conductance peak, but also capture the experimental line shapes well (Fig. 4**f**), demonstrating that the observed spectra are quantitatively captured by the $p_z$-wave pairing model. The fitted weight of $G(V, 90°)$ is relatively small, consistent with the modest tilt angle of the sample.

## Discussion

Our STM/STS measurements establish an unconventional nodal superconducting state with spin-triplet $p_z$-wave pairing in $K_2Cr_3As_3$. The V-shaped superconducting gap persists under magnetic fields far beyond the Pauli paramagnetic limit, while the strongly anisotropic vortex cores reflect the pronounced quasi-one-dimensional anisotropy of the superconducting state. Most importantly, a pronounced zero-bias in-gap conductance peak emerges in the point-contact regime. Combined with simulations of a normal metal–superconductor junction, we identify this zero-bias peak as arising from zero-energy Andreev bound states generated by the sign reversal of a $p_z$-wave pairing order parameter. Similar zero-bias in-gap states have recently been reported in candidate spin-triplet superconductors $UTe_2$[43] and $UPt_3$[44], where they have been associated with unconventional surface Andreev states. Our identification of $p_z$-wave pairing further places $K_2Cr_3As_3$ in the regime of topological nodal superconductivity. Theoretically, noncentrosymmetric nodal superconductors can realize topological phases with symmetry-protected Majorana flat bands within the surface projection of the bulk nodal structure[45–47]. In particular, the $A_2Cr_3As_3$ family has specifically been proposed to host such surface states[31,32]. In this state, the intrinsic array of quasi-one-dimensional $Cr_3As_3$ chains provides a natural architecture of coupled topological superconducting channels—a crystalline analogue of coupled Kitaev chains (Fig. 4**g**). The atomic-scale periodicity and structural uniformity of this chain array therefore provide a distinctive crystalline setting for exploring coupled Kitaev-chain and Majorana surface physics.

The physical origin of this zero-bias conductance peak is the sign reversal of the $p_z$ order parameter[48–50] along the relevant reflected trajectory:

$$\Delta(k) = \Delta_0 k_z \tag{1}$$

$$\Delta(+k) = -\Delta(-k_z) \tag{2}$$

In the Andreev bound-state picture, the incoming electron-like branch and outgoing hole-like branch sample two effective pair potentials, $\Delta_+ = \Delta(k_{in})$ and $\Delta_- = \Delta(k_{out})$. A zero-energy surface or interface state appears when these two branches see a phase difference of $\pi$:

$$2\arccos\left(\frac{E}{|\Delta|}\right) + \delta\varphi = 2\pi m, \;\; m \in \mathbb{Z} \tag{3}$$

$$\delta\varphi = phase[\Delta_-(k_{out})] - phase[\Delta_+(k_{in})] \tag{4}$$

$$\Delta_+(k_{in})\Delta_-(k_{out}) < 0 \;\; \text{for a real order parameter} \tag{5}$$

For $p_z$ pairing in the 90° geometry, the reflected trajectory connects opposite signs of $k_z$. Thus $\delta\varphi = \pi$ and Eq. (3) gives $E = 0$. The observed zero-bias peak is therefore the conductance manifestation of a midgap Andreev bound state formed by constructive interference between trajectories that experience a $\pi$ phase reversal of the superconducting order parameter[48,49]. Interestingly, the zero-bias peak gradually approaches a saturated intensity with increasing $G_N$ and subsequently forms a plateau (Fig. 4**d**). This behavior may reflect the establishment of a stable point-contact geometry, for which the relative weight of the chain-direction transport channels no longer changes substantially upon further tip approach. Consistently, the fitted angular-mixing parameter $x$ remains approximately 0.2 over this regime (Fig. 4**f**).

Among the alternative pairing states considered, a broad zero-bias conductance peak can also arise for a chiral $p_x + ip_y$ state for propagation perpendicular to the chain direction (Supplementary Figure 4**b**, $\theta = 0°$). Previous Knight-shift measurements[27] have suggested possible chiral $p_x + ip_y$ pairing in $K_2Cr_3As_3$. However, this scenario is inconsistent with several key features of our measurements. Instead of a fully gapped superconducting spectrum, we observe a pronounced V-shaped nodal gap. Furthermore, we detect neither Majorana edge states at step edges (Supplementary Figure 5) nor zero-energy Majorana modes in vortex cores (Fig. 3**e**), both of which are characteristic signatures expected for a fully gapped chiral topological superconducting state. Moreover, theoretical studies do not identify the $p_x + ip_y$ state as the leading pairing instability within physically relevant parameter regimes[29,30]. In contrast, the $p_z$-wave state consistently accounts for the nodal superconducting gap, the pronounced zero-bias Andreev bound state and the absence of chiral edge and vortex-core zero modes. Taken together, these results strongly favour spin-triplet $p_z$-wave pairing over the chiral $p_x + ip_y$ state in $K_2Cr_3As_3$.

The relatively high transition temperature of $K_2Cr_3As_3$ further enhances its potential as an experimentally accessible spin-triplet superconducting platform. With $T_c \approx 6.2$ K, above the liquid-helium boiling temperature of 4.2 K, superconductivity can be accessed using standard $^4He$ cryogenic techniques. This transition temperature is substantially higher than those of the prominent spin-triplet candidate $UTe_2$ ($T_c \approx 1.6$ K) and $UPt_3$ ($T_c \approx 0.53$ K), broadening the experimental accessibility of unconventional and potentially topological superconductivity. Moreover, the tunability of the $A_2Cr_3As_3$ ($A$ = Na, K, Rb, Cs) family provides a versatile platform for systematically controlling interchain coupling, Fermi-surface topology, and proximity to ferromagnetic quantum criticality[17–19,21,23,51], offering opportunities to tune and optimize the underlying superconducting and topological states.

These findings establish $K_2Cr_3As_3$ as a rare crystalline realization of intrinsic spin-triplet $p_z$-wave superconductivity in a strongly correlated quasi-one-dimensional system. The combination of its intrinsic $Cr_3As_3$ chain architecture, strong electronic correlations and $p_z$-wave pairing provides a natural setting for exploring how one-dimensional topological superconducting channels evolve upon coupling in a bulk crystal. The nodal superconducting state and zero-energy Andreev bound states identified here further connect $K_2Cr_3As_3$ to topological nodal superconductivity, for which Majorana surface flat bands have been theoretically predicted. More broadly, the coexistence of intrinsic $p_z$-wave superconductivity and a native quasi-one-dimensional chain lattice establishes $K_2Cr_3As_3$ as a crystalline realization of coupled

Kitaev-chain physics, linking unconventional superconductivity in correlated matter to topological Majorana physics.

**Table 1. $K_2Cr_3As_3$ symmetry group $\boldsymbol{D_{3h}}$ and basis function (without SOC)**. Symmetry operations: $E$: identity; $2C_3$: rotation $2\pi/3$ about $z$-axis; $3C_2'$: $\pi$ rotation about in-plane axis; $\sigma_h$: mirror $(x, y, z)$ to $(x, y, -z)$; $2S_3$: $C_3 + \sigma_h$; $3\sigma_v$: 3 vertical mirrors.

| | $\boldsymbol{E}$ | $\boldsymbol{2C_3}$ | $\boldsymbol{3C_2'}$ | $\boldsymbol{\sigma_h}$ | $\boldsymbol{2S_3}$ | $\boldsymbol{3\sigma_v}$ | Basis function |
|---|---|---|---|---|---|---|---|
| $\boldsymbol{A_1'}$ | +1 | +1 | +1 | +1 | +1 | +1 | 1; $k_x^2 + k_y^2$; $k_z^2$<br>(onsite *s*-wave; extended *s*-wave; $d_{z^2}$-wave) |
| $\boldsymbol{A_2'}$ | +1 | +1 | -1 | +1 | +1 | -1 | *f*-wave |
| $\boldsymbol{E'}$ | +2 | -1 | 0 | +2 | -1 | 0 | $(k_x, k_y)$; $(k_x^2 - k_y^2, 2k_xk_y)$<br>(*p*-wave doublet; *d*-wave doublet) |
| $\boldsymbol{A_1''}$ | +1 | +1 | +1 | -1 | -1 | -1 | *f*-wave |
| $\boldsymbol{A_2''}$ | +1 | +1 | -1 | -1 | -1 | +1 | $k_z$<br>($p_z$-wave) |
| $\boldsymbol{E''}$ | +2 | -1 | 0 | -2 | +1 | 0 | $(k_xk_z, k_yk_z)$ |

# Main Figures

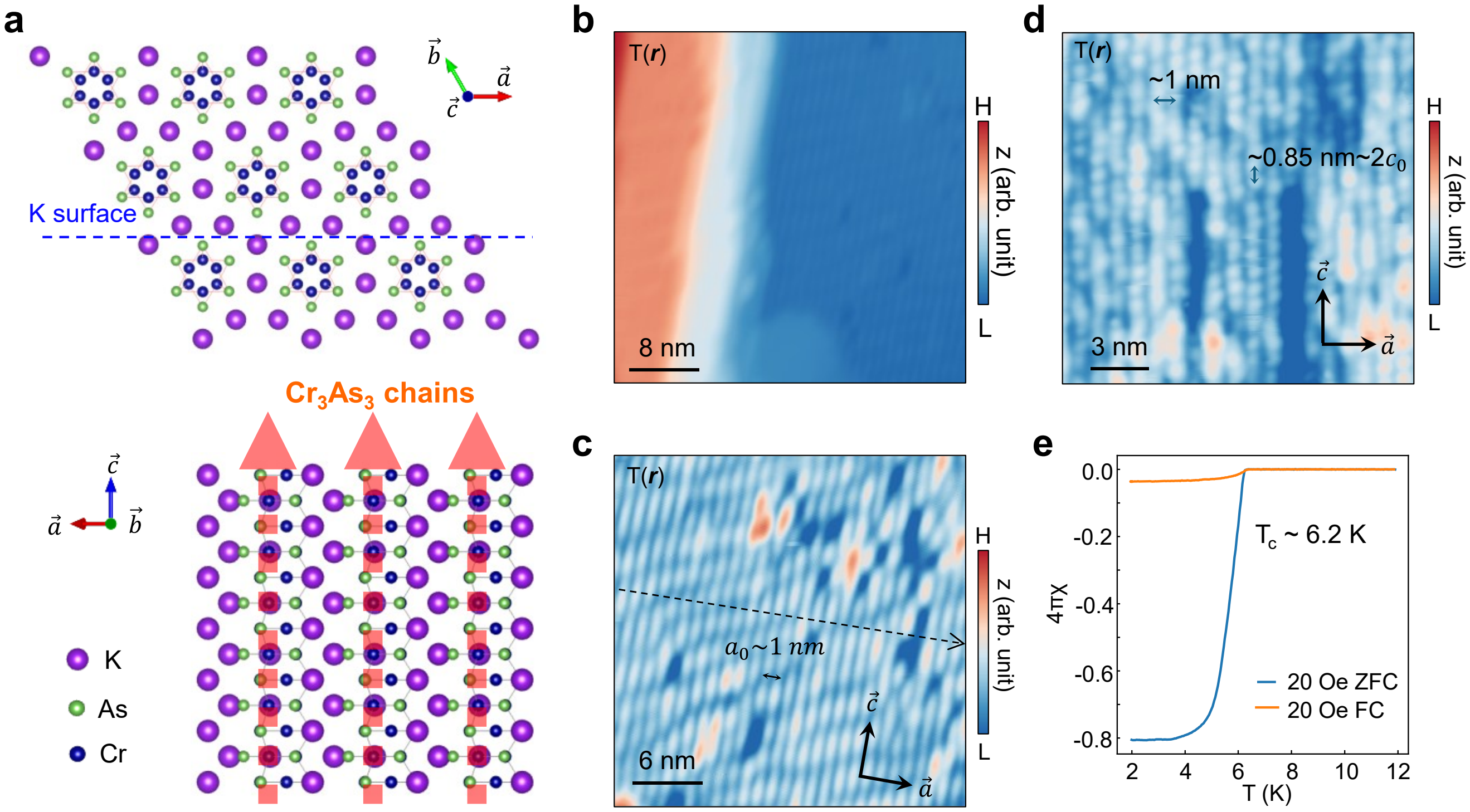

**Fig. 1. Crystal structure of $K_2Cr_3As_3$ and the as-cleaved K-terminated surface**. **a**, Schematic illustration of the $K_2Cr_3As_3$ crystal structure, showing the *ab*-plane view along the *c* axis in the upper panel and the lateral view along the *b* axis in the lower panel, highlighting the one-dimensional $[Cr_3As_3]^{2-}$ chains. **b**, STM topography of the as-cleaved surface, showing a large-scale flat terrace morphology with atomic steps. Measuring parameter: $V_b$ = 100 mV, $I_t$ = 50 pA. **c**, STM topography of the as-cleaved K-terminated surface, showing stripe-like chain features and holes corresponding to K atoms vacancy. The cleaving plane is indicated in (**a**). $V_b$ = 100 mV, $I_t$ = 50 pA. **d**, STM topography of the 1×2-reconstructed K surface, revealing atomically resolved K atoms with a spacing of $2c_0$ along the $\vec{c}$ axis. $V_b$ = 100 mV, $I_t$ = 50 pA. **e**, Temperature-dependent magnetic susceptibility of $K_2Cr_3As_3$. Zero-field-cooled (ZFC) and field-cooled (FC) magnetic susceptibility measured under an applied magnetic field of 20 Oe.

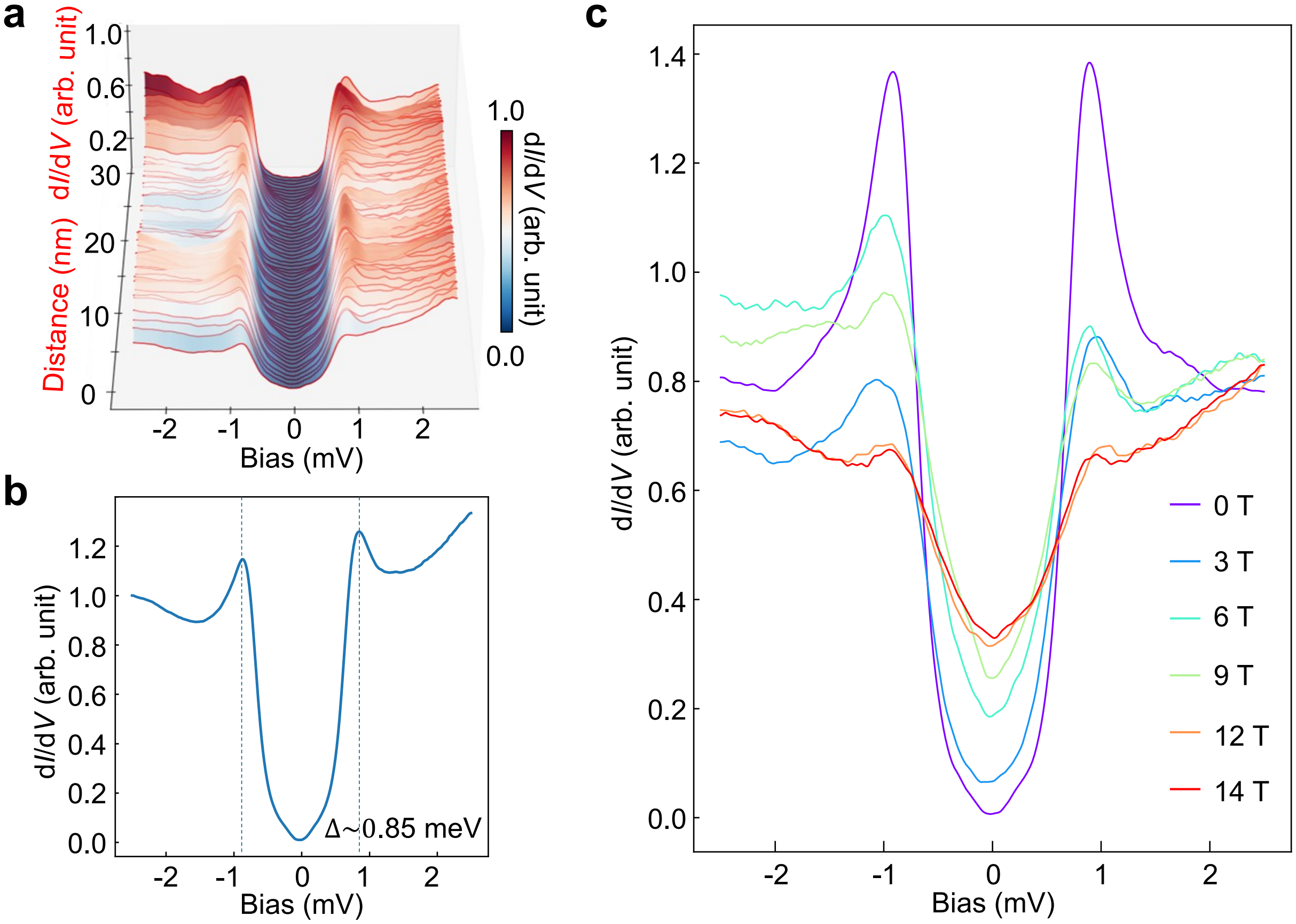

**Fig. 2. Superconductivity beyond the Pauli limit in the $K_2Cr_3As_3$.** **a**, d*I*/d*V* linecut taken along the arrow indicated in Fig. 1**c**, showing the superconducting gap across K2 surface. $V_b = 5$ mV, $I_t = 1$ nA, $V_{lock-in} = 50$ $\mu$V. b, Average d*I*/d*V* spectra from (**a**), showing a V-shaped superconducting gap with a magnitude of approximately 0.85 meV. **c**, Magnetic-field-dependent d*I*/d*V* spectra, showing that the superconducting gap persists up to a high magnetic field of 14 T, exceeding the Pauli limit of approximately 10.4 T. $V_b = 5$ mV, $I_t = 1$ nA, $V_{lock-in} = 50$ $\mu$V.

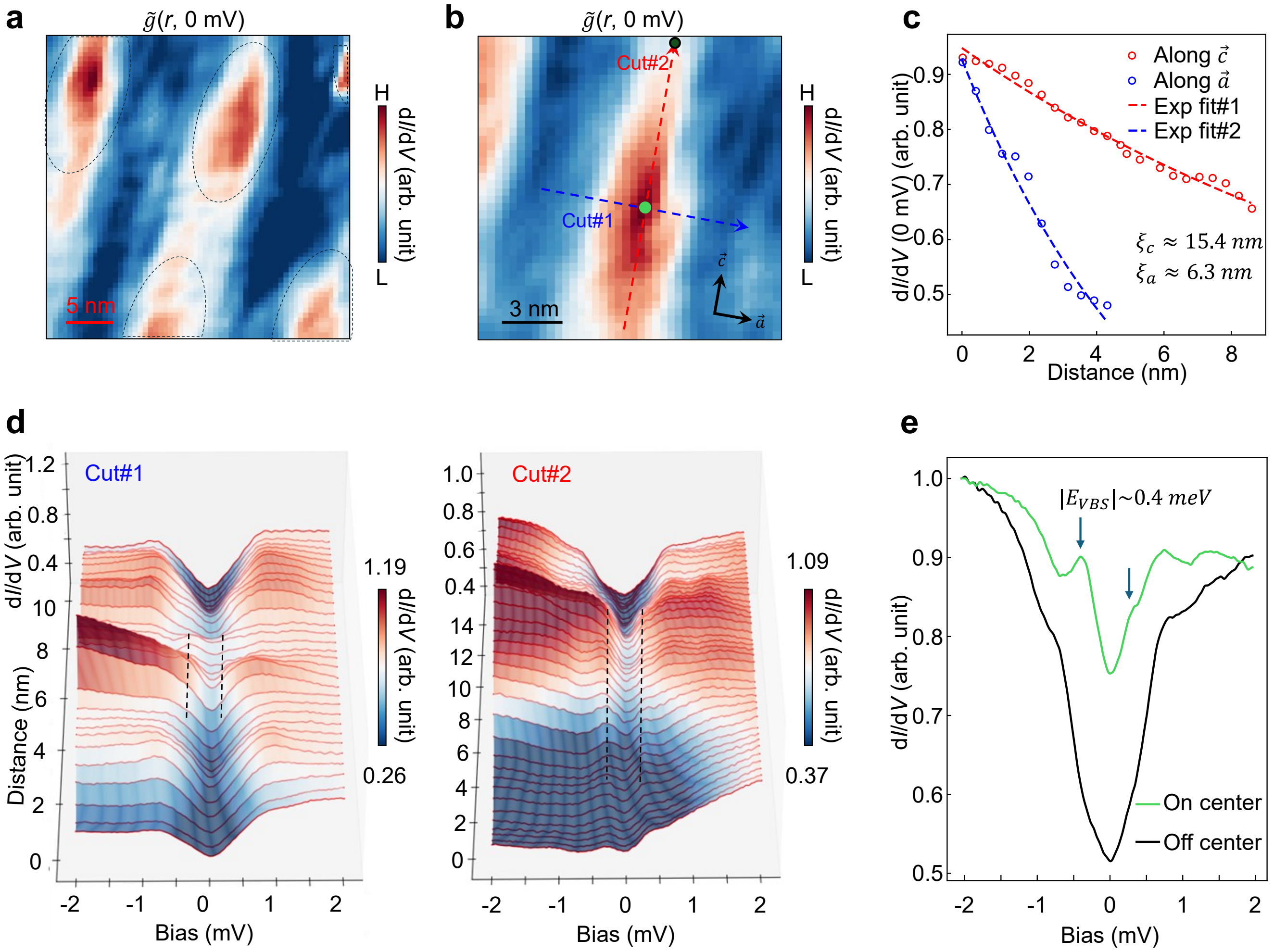

**Fig. 3. Anisotropic vortices and vortex bound states in the $K_2Cr_3As_3$.** **a**, Normalized $dI/dV$ map $\tilde{g}(r$, 0 mV) at $B_z = 12$ T, showing the vortex lattice. $V_b = 5$ mV, $I_t = 1$ nA, $V_{lock\text{-}in} = 50\ \mu$V. **b**, Normalized $dI/dV$ map $\tilde{g}(r$, 0 mV), showing an anisotropic vortex elongated along the $\vec{c}$ direction. $V_b = 5$ mV, $I_t = 1$ nA, $V_{lock\text{-}in} = 50\ \mu$V. **c**, Zero-Bias $dI/dV$ linecuts taken along $\vec{a}$ and $\vec{c}$ directions, respectively, showing different decay lengths of the local density of states away from the vortex center. The linecuts start from the vortex center. Exponential fits yield coherence lengths of $\xi_a \approx 6.3$ nm and $\xi_c \approx 15.4$ nm along $\vec{a}$ and $\vec{c}$, respectively. **d**, $dI/dV$ linecuts along cut#1 (left) and cut#2 (right), as indicated by arrows in (**b**), showing vortex bound states inside the vortex cores. $V_b = 5$ mV, $I_t = 1$ nA, $V_{lock\text{-}in} = 50\ \mu$V. **e**, $dI/dV$ spectra measured at the vortex center and away from the vortex center, respectively, showing a pair of vortex bound states at $|E_{VBS}| \sim 0.4$ meV inside the superconducting gap. The spectral locations are indicated by green and black dots in (**b**). $V_b = 5$ mV, $I_t = 1$ nA, $V_{lock\text{-}in} = 50\ \mu$V.

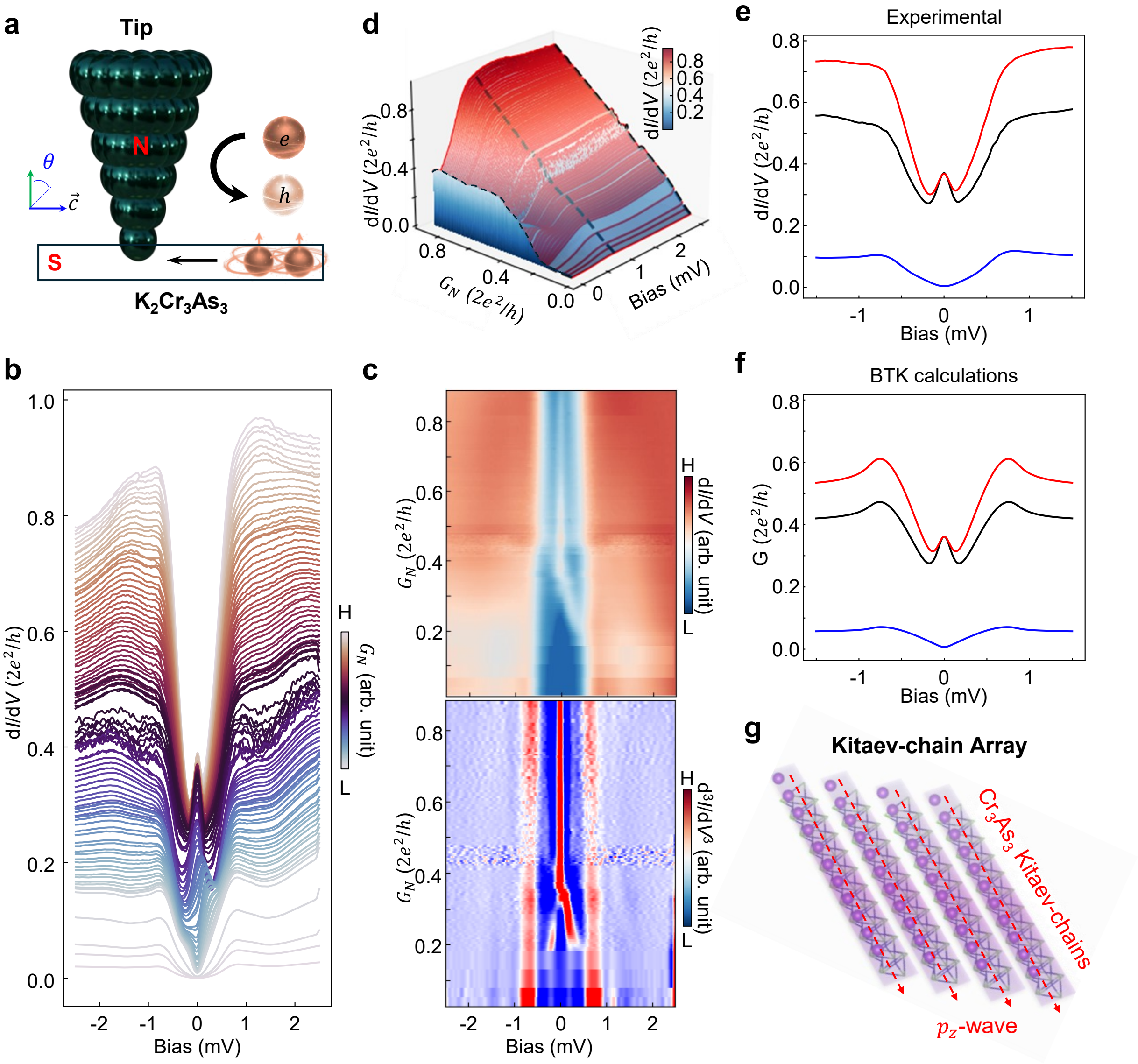

**Fig. 4. Zero-bias in-gap state in point-contact spectroscopy and the Kitaev-chain array formation in the $K_2Cr_3As_3$.** **a**, Schematic of the point-contact STM experiment, illustrating Andreev reflection between the tip and sample. **b**, Evolution of $dI/dV$ spectra with decreasing tip-sample distance (increasing tunnelling junction conductance $G_N$), showing the emergence of a zero-bias in-gap state. $V_b$ = 5 mV, $I_t$ = 10-342 nA, $V_{lock-in}$ = 50 $\mu$V. **c**, Color maps of normalized $dI/dV$ spectra (upper panel) and $d^3I/dV^3$ spectra (lower panel) as functions of increasing $G_N$ (decreasing tip-sample distance), showing the emergence of a zero-bias in-gap state. **d**, Three-dimensional plot of the evolution of $dI/dV$ spectra with increasing $G_N$, showing that the zero-bias in-gap state persists as a conductance plateau. **e**, Selected $dI/dV$ spectra from (**b**), showing the evolution of spectral features with increasing $G_N$. The junction conductance $G_N$ are $0.13\frac{2e^2}{h}$ (blue), $0.57\frac{2e^2}{h}$ (black), and $0.73\frac{2e^2}{h}$ (red), respectively. **f**, BTK calculation of the conductance spectra for a normal metal-superconductor junction with a $p_z$-wave spin triplet pairing symmetry. The curves obtained using $G(V) = xG(V, 90°) + (1 - x)G(V, 0°)$, with $x = 0$ for the blue curve, 0.19 for the black curve, and 0.21 for the red curve. **g**, Schematic of the $Cr_3As_3$ chains, illustrating the formation of Kitaev-chain array in the $K_2Cr_3As_3$.